\ifdefined\ArchiveEdition
  \DocumentMetadata{lang=en-US,pdfversion=1.7,pdfstandard=A-2u,tagging=on}
\fi
\documentclass[11pt,letterpaper]{article}
\usepackage[margin=1in]{geometry}
\usepackage{iftex,amssymb}
\ifPDFTeX
  \usepackage{lmodern}
\fi
\newcommand{\PaperTitle}{Exact subexponential counting of linear extensions}
\newcommand{\PaperAuthor}{Karan Tandon}
\newcommand{\PaperDepartment}{Department of Computer Science}
\newcommand{\PaperUniversity}{Princeton University}

\newcommand{\PaperEmail}{kt4454@cs.princeton.edu}
\newcommand{\PaperDate}{21 December 2026}

\usepackage{amsmath,amsthm}
\IfClassLoadedTF{acmart}{\theoremstyle{acmplain}}{\theoremstyle{plain}}
\newtheorem{papertheorem}{Theorem}
\providecommand{\tightlist}{\setlength{\itemsep}{0pt}\setlength{\parskip}{0pt}}
\ifdefined\ArchiveEdition
  \tagpdfsetup{
    role/new-attribute={aria-banner}{/O /Layout /Placement /Block},
    role/new-attribute={itemize}{/O /List /ListNumbering /Disc},
    role/new-attribute={enumerate}{/O /List /ListNumbering /None},
    role/new-attribute={decimal-items}{/O /List /ListNumbering /Decimal}
  }
  \EditInstance{blockenv}{enumerate}{tag-attr-class=decimal-items}
\fi

\ifLuaTeX
  \usepackage{unicode-math}
\fi
\usepackage[hidelinks]{hyperref}
\hypersetup{pdftitle={\PaperTitle},pdfdisplaydoctitle=true}
\ifdefined\ArchiveEdition
  \tagpdfsetup{math/setup={},math/alt/use=true}
\fi
\title{\LARGE\bfseries\PaperTitle}
\ifdefined\AnonymousReview
  \author{}\date{}
\else
  \hypersetup{pdfauthor={\PaperAuthor}}
  \author{\Large\PaperAuthor\\
    \normalsize\PaperDepartment, \PaperUniversity\\
    \small\href{mailto:\PaperEmail}{\texttt{\PaperEmail}}}
  \ifdefined\NamedReview
    \date{}
  \else
    \date{\normalsize\PaperDate}
  \fi
\fi
\begin{document}
\maketitle
\begin{abstract}
\normalsize
We give a deterministic algorithm for counting linear extensions of
any partial order on $n$ indexed elements in polynomial space and
$2^{O(n(\log\log n)^2/\sqrt{\log n})}\operatorname{poly}(n)$ bit time.
Unary bounds and an order-dependent list replace dense comparisons.
A canonical spanning tree encodes grid maps, and sparse parity tests
and signed equality expansions reduce counting to local tables.
Modular compression extends the algorithm to binary grid bounds,
products of piecewise unary polynomials of linear total degree, and
sparse circuits on comparison outcomes. Consequences
include order polynomials, exact marked order-polytope integrals and
the full Tutte polynomial of sparse graphs. We prove the contraction
bound and sharpen it for sparse lists and supplied covers.

\end{abstract}
\clearpage
\section*{Counting schedules exactly}

If $A,C$ precede both $B,D$, there are four schedules. Allowing ties in
$q$ ordered slots gives $\binom q2+4\binom q3+4\binom q4$ assignments.
The last coefficient counts the schedules.

\begin{papertheorem}[Exact counting]\label{thm:main}
Given a set of generating comparisons on \(n\) indexed elements, we can count exactly the permutations that satisfy them, deterministically in polynomial space and bit time

\[ 2^{O(n\lambda^2/\sqrt L)}\operatorname{poly}(n),
 \quad L=\lceil\log_2(n+2)\rceil,\quad \lambda=\lceil\log_2(2L)\rceil .
 \tag{1}\]

All logarithms are binary.

\end{papertheorem}

Record first differences on a short comparison list and count free bit
components through a canonical Kruskal tree (Section 2). Sparse parity
tests and equality expansions reduce verification of these records to a
small network (Sections 3--4), contracted by Section 5. The weighted grid
theorem sharpens the sparse-comparison rate and gives the applications in
Section 4. Longer names and repeated pairs incur separate input processing cost.

\subsection*{Prior work}
Suppressing polynomial factors, Oka~\cite[Theorem~1]{oka} gives
$33^{n/6}$ time and space. Kozma and Tan~\cite[Theorem~1.1]{kt} give
$(2\sqrt{2})^n$ time in polynomial space and sketch $O(2.7693^n)$ time
in polynomial space~\cite[pp.~14--15]{kt}. Our reduction, like Oka's deadline branching~\cite[Lemma~4]{oka},
selects extreme neighbors. Sparse lists can have linear cover graph
treewidth (height-two orders from bounded-degree bipartite expanders).
At treewidth $t$, Kangas, Koivisto and Salonen~\cite[Theorem~1]{kangas2020}
give $\widetilde O(t!n^{t+3})$ bit time and $\widetilde O(n^{t+2})$ space.
We use grid inversion from Kangas et al.~\cite[Section~3, Eq.~(5)]{kangas2016} and the standard labeled-poset partition identity~\cite[Section~6.4]{becksanyal}.

Kozma~\cite[Theorem~1.1]{ppm} reduces permutation-pattern counting in a
known host order to 3-CNF. For linear extensions the empty order has $n!$
solutions, so a parsimonious reduction needs $\Omega(n\log n)$ variables or
constant-branching nondeterministic steps. This defeats a direct use of
the $O(t/\sqrt{\log t})$ counting exponent of Strassle and
Subercaseaux~\cite[Theorem~1 and Remark~1.4]{strassle}.
Kozma and Tan~\cite[p.~15]{kt} discuss the lack of near-linear
counting-SAT reductions. Weighted reductions remain possible.

We adapt Cruz's rectangles and potential~\cite[Sections~4--6 and Appendix~A]{cruz}
using repeated-column Ryser extraction~\cite[Eq.~(4)]{lundow}, parity
selection~\cite[Section~6]{tensor} and marked counts and subset indices
from Anthropic~\cite[Appendix~D]{anthropic}. Wu and Wang~\cite[Theorem~1 and Sections~5.1--5.4]{fvs}
use similar filters to count feedback vertex sets by size at rate (1),
conditional on OpenAI's contraction theorem~\cite[Theorem~D.1]{tensor}.
Our tests read paths through varying records. Section 4 also checks
the hypotheses of D.1, whose implicit-entry version for linearly many
vertices has been formalized in Lean~\cite{frontier}.

Permutation CSPs were studied by Kim and Gon\c{c}alves~\cite{permcsp}.
Jochemko and Sanyal~\cite[Theorem~2.6]{marked} established piecewise
polynomiality of marked order counts. Fang et al.~\cite[Corollary~2.5]{chainorder}
prove Ehrhart equivalence with the marked chain-order family.
OpenAI~\cite[Corollary~1.3]{tensor} counts proper colorings for fixed
color counts. Bhattacharjee~\cite[Theorem~7.10 and Remark~7.11]{weighted}
computes weighted fixed-domain sums and Tutte evaluations on fixed
integer-state hyperbolas. Our fixed-graph certificates give the full
Tutte polynomial, and modular compression gives a growing-domain
weighted order-counting bound.

\section{Summing local tables}\label{summing-local-tables}

A network sums over Boolean wire settings the product of group tables evaluated on their incident bits.

\textbf{Network lemma.} Suppose there are at most \(s\ge2\) wires and maximum degree at most \(d\ge1\). A uniform evaluator computes each entry from its description in \(2^\theta\operatorname{poly}(p)\) time and \(\operatorname{poly}(p)\) space, where \(p\ge s\) bounds the description length, number of groups and bit precision. Over the integers modulo a power of two, the contraction takes polynomial space and bit time

\[ 2^{O(\theta+s/\sqrt{\log(2+s/d)})}\operatorname{poly}(p).
 \tag{2}\]

For fixed \(\epsilon>0\) and \(d,\theta\le s^{1-\epsilon}\), this is \(2^{O(s/\sqrt{\log s})}\operatorname{poly}(p)\). Section 5 proves the lemma.

\section{What a labeling must certify}\label{what-a-labeling-must-certify}

\textbf{Weighted grid theorem.} Consider maps of \(n\) tasks to the integer grid \(0,\ldots,q-1\), subject to the following input data.

\begin{itemize}
\tightlist
\item
  \(m\) strict or weak comparisons and a bounded-fanin Boolean circuit of size \(r\) on fixed ternary pair tests. Size includes tests, gates and wires. Gates may have rational weights depending on their outputs.
\item
  For each task \(v\), \(k_v\) disjoint allowed integer intervals with rational polynomial weights of maximum degree \(d_v\).
\end{itemize}

For binary inputs of length \(n^{O(1)}\), with \(\sum_v\log(1+k_v)=O((n+r)\lambda)\) and \(\sum_v d_v=O(n+r)\), the sum of products of weights over accepted maps is computable exactly in polynomial space and bit time

\[ 2^{O(\min\{n+r,(n+m+r)/\log(2\lambda)\}\lambda^2/\sqrt L)}
 \operatorname{poly}(n).
 \tag{1a}\]

With unit weights and unrestricted domains, replacing the \(j\) used labels by their ranks preserves acceptance. The grid count is \(\sum_{j=0}^n a_j\binom qj\), where \(a_j\) counts accepted surjections onto \(j\) ordered labels. Forward differences at \(q=0,\ldots,n\) recover \(a_n\), the permutation count. First treat \(0<q\le n^C\) for fixed \(C\), handling empty grids and task sets directly. Fix distinct tie ranks \(\tau(v)\) and write \(u<v\) for lexicographic comparison of \((x_u,\tau(u))\). Cycles are inconsistent. Topological ranks give weak comparisons, reverse topological ranks strict ones, and arbitrary ranks labeled-poset partitions.

Reject a comparison graph if a strongly connected component contains a strict edge. Enforce equality within each component by a fixed path. For comparisons between components, use a topologically ranked weak layer and a reverse-ranked strict layer, equating corresponding label copies by fixed tests. Put unary weights and circuit tests on one layer. This gives one lexicographic list with \(O(n)\) extra fixed tests and preserves counts with constant-factor size overhead.

Take \(N\) to be a sufficiently large fixed multiple of \(n+r\). We encode the circuit\textquotesingle s fixed pair tests and a short, labeling-dependent list of retained lexicographic constraints by one tree. For the bound depending on \(m\), keep the entire comparison list.

\subsection{One tree counts the labelings}\label{one-tree-counts-the-labelings}

Join the tasks by a dummy path. At each task make a path of equal copies with an anchor and one port per retained comparison, fixed pair test or dummy edge. The dummy path ensures connectivity and separate ports give degree at most three.

Use \(D=\lceil\log(\max(2,q))\rceil\) binary digits, numbered from the most significant. Each pair record specifies equality (weight \(D+1\), no pins) or its first differing digit (the weight) and the two opposite bits there. A retained lexicographic constraint allows its required direction, including equality if tie ranks increase. Fixed tests deliver ternary outcomes to the circuit using a fixed two-bit code. Copy edges have weight \(D+2\) and dummy edges weight zero.

Start with bounds \([0,q-1]\). At each task record equality or the first difference with each accumulated endpoint, pinning the equal prefix and differing bit. Express a unary factor as a sum of coefficients times indicators of partial bit assignments. Choose a term by its index and add its pins. Each labeling determines the pair and bound fields uniquely and extends precisely the unary terms it satisfies. At digit \(j\) bits agree in components of edges of weight greater than \(j\). Reject conflicting pins and let \(F\) count unpinned components over all digits. Exactly \(2^F\) maps extend the record, with the same coefficient and circuit-weight product.

Give edges distinct priorities by weight, breaking ties by identifier. Guess a spanning tree \(T\) containing the copy paths. For each non-tree edge \(e=uv\), let \(r_e\) name the components of \(T\) restricted to priorities above that of \(e\) (Section 4). Defer the word equality

\[ r_e(u)=r_e(v).
 \tag{3}\]

These tests characterize the Kruskal tree. In descending order each tree edge is accepted because earlier tree edges cannot close a cycle and each non-tree edge is rejected by (3). Its components agree with the full graph at every weight threshold. Thus pin and multiplicity checks on \(T\) suffice, even for false guesses. Keep coefficients and \(2^F\) outside the signed counting calculation. Fields, circuit values and tree flags use \(O(N\lambda)\) bits if the logarithms of the numbers of unary terms total \(O(N\lambda)\). Together with the order records there are at most \(2^{O(N\lambda)}\) provisional descriptions. Section 4 forces all derived records uniquely. For a fixed list of \(m\) comparisons use \(N=O(n+m+r)\).

\subsection{Strip dense comparisons by unary bounds}\label{strip-dense-comparisons-by-unary-bounds}

Call a vertex of residual outdegree greater than \(L^2\) expensive. Guess the largest-key expensive vertex and its label externally. Impose this label, bound every expensive key above by its key and require its targets\textquotesingle{} keys to exceed it. Delete all edges from expensive vertices into those targets. The key bounds are integer interval bounds, with endpoints shifted according to tie rank. They imply every deleted comparison and certify the unique choice.

The expensive set shrinks, so each round claims more than \(L^2\) previously unclaimed targets. Reverse comparisons and key order (\(x \mapsto q-1-x\), \(\tau\mapsto-\tau\)) and repeat the sweep. The resulting graph \(G_0\) has both degrees at most \(L^2\). Replay each branch to completion, rejecting empty accumulated bounds. Together the sweeps guess \(O(n/L^2)\) names and labels at cost \(O(n/L)\) bits, and partition the labelings exactly.

\subsection{A short list inside the sum}\label{a-short-list-inside-the-sum}

Reduce \(G_i\) on \(A_i\) inside the sum (\(A_0\) is the full task set). Scan in decreasing key order, selecting a vertex with more than \(t_i\) still unclaimed targets and claiming them. Use

\[ t_i=2^{2^i+i+1},\quad P_i=\prod_{j<i}t_j=2^{2^i-1+i(i+1)/2},
 \quad h=\min\{i:P_i\ge L^2\}.\]

At each level \(i<h\) put the selected set at the next level. Retain final constraints and move generated pairs to the next level, merging duplicates.

\begin{enumerate}
\def\labelenumi{\arabic{enumi}.}
\tightlist
\item
  Declare selections and owners. A real owner must be selected and point to its target. Retain this owner edge. Every selected vertex must own more than \(t_i\) targets.
\item
  For \(u\to v\) with \(u\) selected, require a real owner \(o(v)\). Generate \(u\to o(v)\) unless the ends agree.
\item
  Each unselected \(u\) lists at most \(t_i\) of its targets. For each listed \(v\) retain \(u\to v\) and, for real owners, \(o(v)\to u\).
\item
  If targets are skipped, name a threshold \(w_u\) and retain \(u\to w_u\). Every skipped target must have a real owner. Generate \(w_u\to o(v)\) for each such target unless the ends agree. Name the least skipped target owned by \(w_u\) as witness. Without skipped targets both fields must be absent.
\end{enumerate}

Rule 2 makes the owner the greatest-key selected predecessor. Rule 3 puts listed owners before \(u\), while rule 4 puts skipped owners after \(u\) and fixes their least as threshold. Thus the listed targets are exactly those unclaimed at \(u\). Every original edge follows, possibly via its owner. The reverse scan supplies precisely these records at every level and proves uniqueness. Without the guard, one labeling could admit both listed and skipped versions of a target.

Enforce \(|A_i|\le n/P_i\) by the disjoint ownership quotas. Guess the members and labels of \(A_h\) externally in \(O(n/L)\) bits, require the declared membership and impose the labels by singleton intervals. Test final comparisons against their fixed keys. All other retained comparisons keep distinct identifiers recording their ordered endpoints together with rule, issuer, level and local position, even when several comparisons have the same endpoints.

\subsection{Reading an edge without storing the intermediate graphs}\label{reading-an-edge-without-storing-the-intermediate-graphs}

A base edge generates at most one descendant per level. When it continues, its head moves to its owner and its tail either stays selected or moves to its threshold. These two paths can be prepared independently of the decision to continue. Missing pointers lead to a null state. Follow an edge only while the rules generate it. Merging paths cause no ambiguity since all subsequent rules act on the current pair.

Use distances in the undirected \(G_0\). Require owners and listed or witness edges at level \(i\) to span at most \(4^i\), and thresholds at most \(2\cdot4^i\). Indeed the head and tail movements add at most \(3\cdot4^i\) to the length of a continuing edge. Enforce these bounds even on wrong guesses. At each level greedily color the graph joining distinct vertices at distance at most \(32\cdot4^i\). A ball of this radius has at most \(2^{O(4^i\lambda)}\) members, by the degree bound. Use these colors for local name comparisons, tie orders (including the least witness) and sorting. The two endpoints, their pointers, targets and endpoints of base edges reaching this pair lie within the stated diameter by summing the movement bounds. Thus compared names do not collide. Use actual vertices for links. For a pair at level \(i\) order its base origins by the two level-\(i\) colors of their original endpoints. A pointer transmitted as an index in its issuer\textquotesingle s ball is resolved to a vertex before any color comparison. Every operand of a given comparison uses the same fixed-width color encoding, or the same fixed-width exterior rank encoding at the last level.

For each positive edge claim (owner, listed target or witness) require one actual base origin. Certify it by specifying the base edge and its path to the claimed pair. Verify the base edge and each generation at the sites holding the records. Generation uses the declared pointers, flags and list membership, irrespective of whether other rules pass. A selected tail generates when the head has a real owner different from the tail. An unselected tail generates for an unlisted target when threshold and owner both exist and differ. Check selections, memberships, pointer types, quotas, strict list order and agreement of copied fields directly. Each listed entry copies the target\textquotesingle s owner for the guard. Fix all unused fields. Require threshold and witness together, with witness unlisted and owned by the threshold. All higher activity flags are determined by selections.

Leave \textbf{one error bit per base edge}. Follow its path and report the first failure, returning zero if there is none. At each visited pair check that each positive claim on the pair names an origin no later than this one. For a selected tail insist on a real owner. For an unselected tail with unlisted target insist on a threshold and a real owner, and reject a smaller witness candidate with the same threshold owner. At the last level check the ranks. These tests suffice by induction on levels. Every reachable pair has a base origin, and all origins of each positive claim are compared when there are no errors. Therefore only the least origin can be named. A false claim cannot justify itself since its path starts in the fixed graph.

The entire order record, including origins, uses \(O(n\lambda)\) bits. Indeed \(h=O(\log(2\lambda))\), \(4^h=O(\lambda^2)\) and, for every fixed \(c\),

\[ \sum_{i<h}(i+1)^c4^i t_i |A_i|
 \le n\sum_{i\ge0}(i+1)^c4^i2^{i+2-i(i+1)/2}=O(n).\]

A pointer can be an index in a ball around its issuer. A path certificate at level \(i\) needs \(O((i+1)4^i\lambda)\) bits by the same bound. Encode selections at active vertices in level order, so the next active set is determined before reading its records. The number of retained comparisons is \(O(n)\).

\section{Checking few errors and long equalities}\label{checking-few-errors-and-long-equalities}

Choose sparse parity tests on order records alone, then use one rounding to recover the exact tree count. Both steps must bound the cost of false guesses.

\subsection{Choose the parity tests once}\label{choose-the-parity-tests-once}

For a fixed exterior comparison branch, let \(z\in\{0,1\}^{M_0}\) be the error word of an order record, where \(M_0=|E(G_0)|\). Put \(k=\lceil N/L\rceil\). Choose \(H_0=O(N\lambda)\) large enough to bound the log number of order records and also of their tree extensions, before checking the errors or deferred equalities. Put \(H=H_0+k\lceil\log(M_0+1)\rceil\).

Let \(C_k\in[0,2^H]\) sum \(\binom wk\) over order records passing the current tests, where \(w\) is the weight of \(z\). When \(M_0\ge k\), try all lists of \(\lceil M_0/k\rceil\) positions with repetitions and binary coefficients. Combine repeated coefficients modulo two and require even parity. With \(\ell\) rows chosen and position loads \(d_i\), minimize the next value of

\[ (4/3)^\ell C_k/2^H+\frac{\sum_{i=1}^{M_0}2^{d_i}}{M_0(1+2/k)^\ell}.\]

A uniform trial hits an error of any word of weight at least \(k\) with probability at least \(1-e^{-1}\). On a hit its parity is fair. Thus the expected \(C_k\) decreases by at least a quarter. Each position is selected with probability at most \(2/k\). The potential stays at most two, so after \(3(H+2)\) rows \(C_k=0\). Loads are \(O(1+\log M_0+H/k)\), including one more trial row. Use no rows if \(M_0<k\). Break all ties deterministically. The number of trials per round is at most \((2M_0)^{\lceil M_0/k\rceil}=2^{L^{O(1)}}\) when rows are needed.

Every surviving record has \(w<k\), so \(\sum_{j<k}(-1)^j\binom wj=[w=0]\) on its tree extensions. All zero words survive. For each \(F\) and prescribed coefficient products count tree extensions passing the rows and deferred equalities by this signed mark sum. The result \(C_*\) counts zero-error trees. Multiply by \(2^F\) and the coefficient product and sum over exterior branches.

\subsection{Allocate equality precision jointly}\label{allocate-equality-precision-jointly}

For two words of length \(w>0\), use \(A_0=0\), \(A_w=[\text{equal}]\), and \(\Delta_\rho=A_\rho-A_{\rho-1}\). For \(1\le \rho<w\) set \(\beta=\rho+\lceil\log(2w)\rceil\) and view the words as binary coefficient lists of polynomials \(f,g\). Over the field with \(2^\beta\) elements, let

\[ A_\rho=2^{-\beta}\sum_{t,z}[f(t)=z][g(t)=z].\]

For equal words \(A_\rho=1\) when \(\rho>0\). Otherwise the root bound gives \(A_\rho\le2^{-\rho}\) for \(\rho<w\) and \(A_w=0\). Consequently \(|\Delta_\rho|\le4\cdot2^{-\rho}\). Empty words need no test. At grade \(\rho\) choose \(+A_\rho\) or \(-A_{\rho-1}\) (omit \(A_0\)). The branch \(A_w\) uses one common \(w\)-bit word. Each other branch uses the two field elements for its chosen \(A_\ell\). Each half checks only its own polynomial evaluation. The roots of \(X^{2^\beta}-X\) form a field of size \(2^\beta\). The elements in shorter squaring orbits number at most \(\sum_{i=1}^{\lfloor \beta/2\rfloor}2^i<2^\beta\), so an orbit of length \(\beta\) has an irreducible binary orbit polynomial. Enumerating monic polynomials and testing divisibility takes polynomial time since \(\beta=O(L)\).

Suppose there are at most \(M\) equalities per term of a signed sum with absolute coefficient mass at most \(2^H\). Replace their product by the telescoping expansion restricted to total grade at most \(R=2(H+4M+4)\). Keeping all internal choices of every retained grade tuple, the omitted mass is bounded by

\[ 2^{H-R/2}\left(4\sum_{\rho\ge1}2^{-\rho/2}\right)^M\le1/16.\]

Use unary grades, a sign bit and the test parameters, with canonical boundaries. Total code length and binary denominator exponent are \(O(R+\sum\log(2w))\). This bound applies equally to each copy of the codes transmitted to its operand sites.

\subsection{Recover a count by one rounding}\label{recover-a-count-by-one-rounding}

For a trial query choose an unordered mark set of \(k\) distinct error positions, all required to be one. For a final query choose a set of size below \(k\) with sign \((-1)^{\text{size}}\). These implement \(C_k\) and \(C_*\) respectively. Even with signed marks the absolute coefficient mass before expansion is at most \(2^H\), since there are at most \((M_0+1)^k\) sets. In the tree family first apply the equality expansion just described to the \(O(N)\) tree tests, treating parity and marks as exact indicators. Its log mass before any expansion is at most \(H=O(N\lambda)\). The tree grades and codes total \(O(N\lambda)\), and the error is at most \(1/16\). Fix an upper bound \(Q=O(N\lambda)\) on the binary denominator exponent of any retained tree term. In the order family there are no tree tests and \(Q=0\).

Expand each even-parity indicator over integers as \((1+\prod_i(1-2z_i))/2\). An empty subset contributes one, a nonempty subset of \(l\) row positions contributes \((-1)^l2^{l-1}\prod_i z_i\). Discard terms selecting more than \(H+\ell+Q\) positions across the \(\ell\) rows. Each discarded coefficient is divisible by \(2^{H+1+Q}\), hence even after multiplying by a dyadic tree coefficient it contributes an integer multiple of \(2^{H+1}\). The retained rational sum, with exact error indicators, is therefore within \(1/16\) of an integer congruent to the requested count modulo \(2^{H+1}\). There are \(O(N\lambda)\) requested occurrences including marks.

To check a requested error, guess the deterministic trace up to its first failure. Include short scalar reads (flags, presence and list lengths) and verify them at their sites. For list membership specify the hit index or gap, testing equality or the two strict bounds (one at an end). For a word comparison specify equality or the first differing bit and order. Check types, existence, lengths, differing bit, branch and stopping rule directly. Defer equality of the earlier prefix or of the entire word on a tie. With these equalities there is one transcript for a true error and none for a false one. Every attempted read, including one on a false branch, must have defined operands.

The tail supplies its selection, list, witness, threshold and origins, the head its owner and origin, and the base edge its endpoint colors. Compare the tail with the owner, the threshold with the owner, the head with the witness, and each relevant origin with the base pair. At the last level compare exterior ranks. There are constantly many comparisons per level, of width \(O(4^i\lambda)\) except for the \(O(L)\) final ranks. The transcript, including first-difference indices and hit or gap indices, has length \(O(\lambda)\) since \(\sum_{i<h}(\log(2t_i)+i+\log(2\lambda))=O(\lambda)\). The sum of \(\log(2w)\) over its deferred nonempty word prefixes obeys the same bound.

Apply the equality expansion to all transcript prefix tests together. Before these tests the absolute coefficient mass is at most \(2^{O(N\lambda^2)}\): order and tree records and tree codes cost \(O(N\lambda)\) bits, parity coefficients have magnitudes at most \(2^{O(N\lambda)}\), selected occurrences and marks have subset codes of length \(O(N\lambda^2)\) among \(NL^{O(1)}\) positions, and transcripts take \(O(N\lambda^2)\) bits. Thus the prefix grades, codes and denominator exponents also total \(O(N\lambda^2)\), introducing error at most \(1/16\).

Section 4 counts the expanded terms in unsigned cases by sign and numerator and denominator exponents. Primary choices have canonical descriptions of length \(O(N\lambda^2)\), with derived records unique even before deferred equalities. Thus \(O(N\lambda^2)\) modulus bits suffice for exact unsigned counts. Sum with the signed dyadic coefficients using a common denominator of exponent \(O(N\lambda^2)\), so numerator lengths also remain \(O(N\lambda^2)\). Round the complete sum (error at most \(1/8\)) and reduce modulo \(2^{H+1}\). The same oracle counts trial rows and final tree extensions. With a fixed graph omit the error filter, use the equality lemma with log mass \(O(N\lambda)\) and \(O(N)\) tree tests, then round. Compute all caps from integer field and code size bounds.

\section{Implementing the counts}\label{implementing-the-counts}

We construct the unsigned-count networks from Section 3. Enlarge \(N=O(n+r)\) to bound the number and total mass of active graph copies, and \(W=2^{O(\lambda^3)}=n^{o(1)}\), increasing its constant as needed. In the fixed-graph route \(N=O(n+m+r)\). During row selection omit all tree fields and assembly.

\subsection{Ranked messages}\label{ranked-messages}

Use sites for tasks, permanent incidences, circuit gates, rows and potential marks. Order permanent ports before the anchor. Tasks host optional ports after the anchor in identifier order. A designated permanent incidence chooses edge fields and test codes for both ends. Send fixed pair outcomes along the circuit, splitting test and gate fanout by copy gates for bounded site degree. Local checks of gates and acceptance fix gate values uniquely, adding \(O(r)\) bits and sites. Split each class evenly into \(J=\lceil N^{1/4}\rceil\) groups.

Each message type has a fixed polynomially enumerable universe of directed links with occurrence indices and roles. Guess externally link counts and total framed payload lengths per ordered group pair and type. Shared wires encode subset ranks and payloads in link order, framing a \(p\)-bit payload in \(O(\log(2+p))\) extra bits. Rank and unrank by binomial counts of successive completions. For \(K>0\) used links among \(U\) possibilities, rank lengths total at most

\[ \log\binom UK+O(J^2)\le K\log(eU/K)+O(J^2).\]

The product of group-pair subset counts is bounded by the unrestricted count. Empty sets take no data. Both ends check canonical ranks, roles and exact field consumption, requiring all outgoing messages dictated by local choices and instructions. Fix unused fields and forbid repeated occurrence identifiers. Guess and check group subtotals for marks, grades, signs, exponents and \(F\). For weighted counts modulo a polynomial-size prime \(\pi\), also guess each group\textquotesingle s product of unary coefficients and gate weights modulo \(\pi\). The primary record determines it independently of signed expansions. Recover unsigned counts separately for each product tuple before applying its weight. This costs \(O(JL)\) exterior bits with the same precision. All subtotals and exterior lengths are forced by each completed term.

\subsection{Comparison records and error queries}\label{comparison-records-and-error-queries}

A level-\(i\) owner, listed edge or witness sends its positive-origin certificate to all sites on the path. They check pointer moves, admissions and generation. Owners check selection and their receipt quotas. The named sites check copied owners. Retained comparisons appear at exactly their two designated endpoints, with their identifiers, digit weights and tree flags agreed. For each non-tree edge its issuer chooses one signed tree-test code, copied at both ends. Check the optional copy paths locally. At level \(i\) there are \(O((i+1)t_i|A_i|)\) used links among \(n2^{O(4^i\lambda)}\) possibilities. Copying whole certificates adds only a factor \(i+1\). The series in Section 2 bounds ranks and ordinary data by \(O(n\lambda)\), including the entropy terms \(K\log(en/K)=O(n)\) per level. Fixed ports need \(O(\lambda)\) bits each for weight and tree flag and a known link for the variable test code, if present. Charge all tree codes by their actual lengths including framing, totaling \(O(N\lambda)\) under the global tree-grade cap.

Each selected row occurrence or mark sends its transcript and prefix-test instructions to both base sites. The selecting group checks control flow and base operands. Every read specifies its local field or list position, claimed outcome and test parameters, with the operand sites checking their own halves. Among \(NL^{O(1)}\) possible occurrences, ranks cost \(O(N\lambda^2)\), as do transcripts and prefix codes.

To send each instruction only a constant number of times, prepare the head and tail paths of Section 2 in two segments, split at \(c=\lfloor h/2\rfloor\). Every base site prepares the first, and each member of \(A_c\) prepares the second, omitting empty segments. Store direct links from the segment start to every nonnull step. Check the complete array, starting at that site, checking each next pointer against the local record at the preceding step, with real destinations active and nulls persistent. These tests uniquely determine the arrays independently of the guessed transcripts. Separate link types by level and role. A destination and its next pointer at level \(i\) have \(O(4^i\lambda)\)-bit relative addresses, so the arrays and their ranks cost

\[ O(n\lambda 4^c+(n/P_c)\lambda 4^h+(n+J^2)(h+1))=O(N\lambda^2),\]

using \(2^h=\Theta(\lambda)\), \(4^c=O(\lambda)\) and \(\log P_c=\Omega(\sqrt\lambda)\) for large \(n\). The start routes the instructions for each step in a bundle on its prepared link, sending the suffix once to the junction for the second array. Concatenate in incoming link and occurrence order with step delimiters. Enforce complete lists including empty ones. Even a false guessed comparison follows these paths, whose successors are set by local flags independently of deferred equalities. Reject absent operands and reads through null. This costs \(O(N\lambda^2)\) bits without a separate link rank per instruction.

\subsection{Exposing the tree}\label{exposing-the-tree}

Give permanent copies and anchors mass one and level-\(i\) optional copies mass \(4^i\). The series in Section 2 bounds total mass by \(N\). Recursively split at the least weighted centroid, the least vertex whose removal leaves components of at most half the mass. One exists by walking into any component of more than half the mass until none exists. Above mass \(B=L^2\) expose the centroid as a singleton piece and recurse on its components. Stop at subtrees of mass at most \(B\), named by their least centroids. Exposed subtrees are disjoint within each dyadic mass scale, giving \(O(N/B)\) exposed centroids and \(O(N/B+1)\) pieces and cuts.

Guess the piece names, masses and exposed flags, and the cut edges with priorities and endpoint pieces. Use distinct identifiers and sorted, canonical exterior lists throughout. Require the quotient of pieces to be a tree. The exterior can verify the split rule recursively on this weighted quotient. For mass above \(B\), an exposed singleton must have all remaining sides of at most half the mass. If a side has exactly half, compare the singleton\textquotesingle s name to its actual neighbor on that cut. Two distinct weighted centroids must be adjacent with equal masses on either side of their edge: otherwise the positive intermediate mass forces one side above half. Thus this check gives the least centroid in the original tree. Delete it and recurse on the quotient components. At mass at most \(B\) require exactly one unexposed piece. Each piece will verify its guessed mass, type and cut incidences.

A piece\textquotesingle s terminals are the vertices incident to cuts. Keep the minimal subtree joining them, suppressing degree-two nonterminals and giving each compressed edge the minimum priority along its path. With one terminal keep it, and with none keep nothing. This graph has size linear in the terminal count because all its leaves are terminals. Guess these graphs externally and connect them by the cut edges, with each piece checking its own graph. The resulting compressed tree preserves connectivity of terminals at \textbf{every priority threshold}. Indeed a path through a compressed edge survives exactly when its minimum priority exceeds the threshold.

For a non-tree edge \(e\), a piece computes the component of its endpoint using its own edges of priority greater than that of \(e\). If the component contains no terminal, its name is the least vertex in it. Otherwise take the least terminal in the corresponding exterior component at the same threshold. This names the full component uniquely, regardless of which piece is consulted, and provides each side of (3) without sending a path answer. Names use a common fixed width \(O(L)\).

For digit \(j\), use the threshold of edges of weight greater than \(j\). Check pin agreement on each local component and give every terminal its local pin status, none, zero or one. The exterior guesses these statuses and the pieces verify them. Combine statuses of terminals in each exterior component, rejecting conflicts. Count unpinned components locally if they contain no terminal and externally once per exterior component containing a terminal. This gives \(F\) even before (3) passes. With \(O(N/B)\) cut endpoints, all exterior data costs \(O((N/B+1)L)\) bits, including priority identifiers and the \(D\) pin statuses per terminal.

\subsection{Assembling the pieces}\label{assembling-the-pieces}

Use the same centroid rule to subdivide every small piece down to singletons. An internal node has at most four children, the centroid singleton and the other components, and is hosted at its centroid. Each copy hosts at most one internal node and one leaf. The height inside a piece is \(O(\log B)=O(\lambda)\).

Every active copy has its compulsory leaf. Check its incident edge data, anchor fields and signed tree equality code (for non-tree edges only) against its own site. Permanent copy-path edges have fixed ports and optional ones use consecutive active identifiers at the anchor. Both ends agree on edge membership in \(T\), requiring every copy edge in \(T\). Each activated node sends its subtree to exactly one parent or is a prescribed piece top. Check both ends of each assembly link. An internal node checks disjoint child records, its own singleton and joining tree edges. Their union must be a nonsingleton tree with consistent incident records and its children must give the least-centroid split. It sends exactly that union. The vertex count must strictly increase toward a parent.

At each named piece host require the designated top. Its recovered piece must have no uncut tree edge leaving and precisely the externally prescribed cut incidences. Require all named cut endpoints active at their sites with the specified edge identifiers and priorities. The top identifies these endpoints from its recovered copies and checks their piece names. It verifies the exterior mass, type, compressed tree and pin statuses and applies its signed test codes to its component names in (3) using the exterior data. No inactive copy has records or links. Consequently every compulsory leaf reaches a unique top, and checked unions and the quotient tree force an actual spanning tree. Conversely that tree forces the entire exterior, interior splits and transmissions uniquely. This argument precedes the deferred equalities.

Send a subtree by traversal in fixed port order from the starting copy, known from the link, including its leaf records. Reject repeated vertices and inconsistent or noncanonical traversals. The full identifiers can be reconstructed along the traversal. At either end an edge between copies of masses \(a,b\) takes \(O((a+b)\lambda)\) bits to describe. Permanent ports are fixed. A level-\(i\) optional comparison is identified by its endpoints, rule, issuer and local position. Its endpoints (including guard edges through the owner) lie at distance at most \(2\cdot4^i\) in \(G_0\), and its issuer is one endpoint. Describe the other endpoint and issuer by ball indices at the incident site. An optional copy-path neighbor at the anchor has its relative token identifier, allowing edges bypassing inactive slots. This bound also covers the transition to permanent ports.

Use a link type for each dyadic parent mass interval \([u,2u)\). There are \(O(N/u)\) parents since the corresponding subtrees are disjoint. A path from a child\textquotesingle s host to its parent has total endpoint mass below \(4u\). There are \(O(N)\) permanent starts and at most \(n2^{O(u\lambda)}\) optional starts of mass at most \(2u\) by the ball and token bounds. Thus there are at most \(N2^{O(u\lambda)}\) possible links. For an explicit universe enumerate potential copies and edges (polynomially many), restricting masses to at most \(2u\), and keep pairs with shortest weighted path below \(4u\), weighting an edge by the sum of its endpoint masses. Include leaf and internal roles and the starting copy in the link. Every pair in this universe has a short traversal description, proving the universe bound even on unrealized guesses. Subset ranks therefore cost \(O(N\lambda)\) per scale, by \(K\log(eU/K)\) for \(K=O(N/u)\) used links.

At each depth transmitted subtrees are disjoint, costing \(O(N\lambda)\) bits in total. Send unary term indices and reconstruct their pins from the input. For exterior ports charge each neighbor mass at most three times by the degree bound. Tree codes total \(O(N\lambda)\) bits, and a subtree carries each leaf code once. Over \(O(\lambda)\) depths and scales the wire cost is \(O(N\lambda^2)\), including framing and group-pair overhead.

\subsection{Network cost and exact recovery}\label{network-cost-and-exact-recovery}

Enforce the global caps and each group\textquotesingle s aggregate incident link, length and private-bit caps before contraction, including links internal to the group. The capacities are computed from sites and available slots. The radius bound gives \(2^{O(4^h\lambda)}\) nearby issuers per task, each with \(L^{O(1)}\) comparison and certificate slots and path roles. Each base vertex and parity row has \(L^{O(1)}\) raw occurrences by the load and row-length bounds, with at most one additional mark per position. False transcripts use only the prepared paths. Thus even allowing full field widths and \(O(L)\)-bit link identifiers, the total potential slot payload per site is at most \(W\). Permanent ports and circuit gates have bounded roles. Each assembly node has one parent and at most four children (or the fanout below), with payload bounded by piece mass times maximum leaf width including adjacent ports. These fit the same cap. Bound a group-pair length by its count times maximum message width (zero for zero links), summing incident caps over partners and types. Polynomial link universes use at most \(O(L)\) rank bits per represented link plus rounding.

There are \(O(NL^{O(1)})\) sites in balanced classes. Hence degree and private bits per group are \(N^{3/4+o(1)}\) even for infeasible guesses. Enumerate the bounded lists and fields, checking ranks and local predicates in polynomial time per choice. The table counts local completions. Wire agreement and the forced records give a bijection with the unsigned descriptions of Section 3, costing \(O(N\lambda^2)\) primary bits, or \(O(N\lambda)\) in the fixed graph. Use those many modulus bits plus a constant for exact unsigned recovery.

For the general route take \(s=\Theta(N\lambda^2)\), large enough to cover all wire caps. Exterior choices require \(O(n/L+(N/B+1)L+J^2L(\lambda+h+1))=O(s/\sqrt L)\) bits, with \(B=L^2\). Trial row enumeration has log cost \(L^{O(1)}\) and also fits. The local bounds give \(d,\theta=N^{3/4+o(1)}\). Apply (2) sequentially, with polynomial space for rounding and final sums. This proves the small-grid count, including circuit constraints and weighted residues.

\subsection{A fixed graph}\label{a-fixed-graph}

For a fixed list skip thinning, internal selection and parity tests. Use the fixed degree-three copy graph of \(N=O(n+m+r)\) vertices, including its dummy path, with unit masses and the tree equality expansion alone. Field widths are \(O(L)\) and tree codes total \(O(N\lambda)\). Keep every leaf but retain internal centroid nodes only every \(\ell_0=\max(1,\lfloor\log_4\lambda\rfloor)\) levels inside each small piece. A retained parent checks the canonical split to that depth, including its exact frontier and early leaves. Fanout is at most \(4^{\ell_0}=O(\lambda)\). Payload costs \(O(N\lambda)\) per retained depth, hence \(O(N\lambda^2/\ell_0)\) overall.

For mass scale \([u,2u)\) the fixed degree-three graph gives \(N2^{O(u)}\) possible links. If \(q_u\) are used, \(\sum u q_u=O(N\lambda^2/\ell_0)\) by charging parent mass times fanout at each retained depth. Since \(\sum q_u=O(N)\) and there are \(O(\lambda)\) scales, concavity gives \(\sum_{q_u>0}q_u\log(eN/q_u)=O(N\log(2\lambda))\). Thus ranks fit the same wire bound. Apply the preceding capacity checks with the new fanout and \(s=\Theta(N\lambda^2/\ell_0)\), choosing a sufficient constant. Exterior cost and local work fit since \(\log N=\Theta(L)\). Taking the faster route gives (1a) for small grids, including weighted residues.

Both routes meet the bounds of OpenAI\textquotesingle s contraction theorem and its formalized variant. Fold isolated group entries into a scalar using at most \(p\) extra evaluations. The remaining vertex count is at most twice the wire count. Subdivide wires by equality groups, order the two vertex classes consecutively and pad with independent wires forced to zero. There are now between \(s\) and \(O(s)\) wires and \(O(s)\) vertices, with degree and entry log time \(o(s^{9/10})\) and \(O(s)\) modulus bits.

\subsection{Large grids and polynomial weights}\label{large-grids-and-polynomial-weights}

Clear rational denominators in each factor and choose a prime \(\pi>n+E\), with \(E=\sum_v d_v\). Cut the grid at interval boundaries into cells of length \(g\) starting at \(a\). Each task\textquotesingle s polynomial is fixed within a cell (zero outside allowed intervals). The task-to-cell assignment and ordered equality classes within each cell determine every comparison and circuit value.

For a cell using \(b\) distinct labels, write their positions as \(a+i-1+\sum_{j<i}h_j\), \(1\le i\le b\), where \(h_0,\ldots,h_b\ge0\) are gaps summing to \(g-b\). The product of its unary weights is a polynomial in \(a,h\) of degree at most the sum \(d\) of its task degrees. Expand in the basis \(\prod_j\binom{h_j}{e_j}\), with integer polynomial coefficients in \(a\) of degree at most \(d-\sum_j e_j\), by successive finite differences. Summing over the gaps replaces this basis term by

\[ \sum_{\sum h_j=g-b}\prod_j\binom{h_j}{e_j}
 =\binom{g}{b+\sum_j e_j}.\]

Multiply the generating functions \(z^{e_j}/(1-z)^{e_j+1}\) to obtain the identity, with both sides zero for \(g<b\). Pattern weights are thus polynomials in cell starts and binomial coefficients of lengths, of degree at most \(n+E\). All lower binomial indices \(k\) are below \(\pi\), so \(\binom gk\) modulo \(\pi\) is determined by \(g\) modulo \(\pi\) via the falling factorial divided by \(k!\). Reducing cell lengths to residues preserves counts modulo \(\pi\), even as starts and interval endpoints shift. The new grid is polynomial-size for polynomial-size \(\pi\).

For each polynomial piece \(f\), express it on this binary grid as a multilinear polynomial in its \(D\) bits. The coefficient of a subset \(S\) is

\[ c_S=\sum_{T\subseteq S}(-1)^{|S|-|T|}f\left(\sum_{j\in T}2^{D-j}\right)\pmod \pi.\]

Only subsets of size at most \(\deg f\) occur, and evaluating all coefficients costs polynomial time since \(3^D\) is polynomial. Each monomial pins its named bits to one. Intersect it with the disjoint interval masks from first differences with the bounds, retaining term identifiers. There are \(O(k_v(D+1)^2\min\{2^D,(D+1)^{d_v}\})\) terms at task \(v\). The first bound gives polynomial lists and \(O(L)\)-bit individual indices, the second total index length \(O((n+r)\lambda)\). Count modulo \(\pi\) using the group coefficient products and the same network.

The cleared count has polynomial bit length by bounding each unary weight by its absolute coefficient sum times \(q^{d_v}\), then multiplying factor bounds and \(q^n\). Enumerate primes above \(n+E\) by trial division. The central binomial coefficient \(\binom{M}{\lfloor M/2\rfloor}\ge2^M/(M+1)\) divides \(\operatorname{lcm}(1,\ldots,M)\) since each prime valuation is at most \(\lfloor\log_p M\rfloor\). The product of distinct primes through \(M\) therefore has log at least \((M-\log(M+1))/\log M\). Dropping primes at most \(n+E\) costs at most \((n+E)\log(2+n+E)\). A polynomially large \(M\) makes the remaining product exceed twice the absolute count bound. Chinese remaindering and division prove (1a).

\subsection{Further consequences}\label{further-consequences}

For a labeled poset with unit weights, unrestricted domains and no circuit, let \(d_j\) count extensions with \(j\) tie-rank descents. Labels increase weakly along an extension and strictly at descents. Sorting by label and tie rank recovers the extension uniquely. The grid polynomial is therefore \(\sum_{j=0}^{n-1}d_j\binom{q+n-1-j}{n}\). At \(q=1,\ldots,n\) this is a triangular system with diagonal one, giving the descent distribution. The binomial expansion in Section 2 also evaluates ordinary order polynomials at binary \(q\).

Consider a bounded real region with rational unary intervals and the same comparisons and circuit. Translate to nonnegative labels and clear endpoint denominators by \(K\). For integer \(t\ge1\) sum \(\prod_v(tK)^{d_v} f_v(z_v/(tK))\) over grid points \(z/(tK)\) of the region, including circuit weights, to get \(A(t)\). Singleton boundary cells and intervening open gaps of integer labels have affine starts and lengths in \(t\). The homogenized product has degree at most \(E\) in \(z,t\), so the gap identity makes \(A(t)\) polynomial of degree at most \(n+E\), including empty gaps. The bounded integrand is continuous off finitely many hyperplanes, hence its integral is \(\lim_{t\to\infty} A(t)/(tK)^{n+E}\). Evaluate at \(t=1,\ldots,n+E+1\) and divide the \((n+E)\)-th difference by \((n+E)!K^{n+E}\).

In a marked order polytope the fixed markings give unary bounds on free tasks. The marked chain-order transfer replaces each designated chain coordinate by \(y_v=x_v-\max_{u\lessdot v}x_u\) and leaves the others fixed. Along a chain with only transformed interior vertices the sum of their new coordinates is bounded by the endpoints\textquotesingle{} difference. Conversely recover \(x_v\) in topological order by adding the predecessor maximum at transformed vertices. The chain inequalities ensure monotonicity at the unchanged endpoints, because each predecessor maximum expands as a maximum of chain sums. This bijection preserves volume (it is piecewise triangular with unit diagonal) and the lattice for integral markings. Thus the volume bound also applies to rational marked chain and chain-order polytopes, and the lattice-count bound applies to integral markings or to the denominator-cleared lattice.

For a simple undirected graph with \(m\) edges use the fixed-graph tree count with one digit and no pins. Choose an edge set \(A\), assigning weight two to its edges and zero to the others. Copy edges have weight three. The resulting \(F\) is the component count \(c(A)\), including isolated vertices. Recover counts by \(F\) and \(|A|\) (one more group subtotal), without multiplying by \(2^F\). Each subset has exactly one Kruskal tree. These counts give the entire polynomial \(\sum_A (X-1)^{c(A)-c(E(G))}(Y-1)^{|A|-n+c(A)}\), the Tutte polynomial, in time \(2^{O((n+m)\lambda^2/(\sqrt L\log(2\lambda)))}\operatorname{poly}(n)\) and polynomial space.

\subsection{A supplied cover}\label{a-supplied-cover}

Suppose nonempty sets cover all tasks and each generating comparison. Optionally guess labels of a supplied subset \(S\) externally. For remaining tasks, let \(R_S\) count appearances beyond the first and \(d_S\) be the maximum number of repeated tasks in a set. At \(q=1,\ldots,n+1\), assign comparisons to containing sets and chain each remaining repeated task\textquotesingle s appearances by \(O(L)\)-bit wires. Each table checks grid bounds, chain agreement and comparisons among repeated and guessed labels, turning other incident comparisons into unary bounds. Delete those tasks. The connected components of each set\textquotesingle s undirected graph of remaining assigned comparisons are its private components, with maximum size \(a_S\) (zero if none). Count them separately with the new bounds. Each global map contributes once. Use a modulus above \((n+1)^n\) and grid differences.

Enumeration gives log entry time \(\theta=O(a_SL)\). If \(a_S\ge n^\eta\) for fixed \(\eta>0\), pad smaller components to \(a_S\) tasks fixed at zero and use the grid algorithm, giving \(\theta=O(a_S\lambda^2/\sqrt L)\). With \(O(R_SL)\) wires and degree \(O(d_SL)\), (2) gives

\[ 2^{O(|S|L+\theta+R_SL/\sqrt{\log(2+R_S/d_S)})}\operatorname{poly}(n+R)\]

in polynomial space, with \(R\) all original repetitions and the wire term zero for \(R_S=0\).

\textbf{Supplied-cover bound.} For \(|S|=O(n/L^2)\), \(a_S=O(n/(\sqrt L\lambda^2))\), \(d_S\le n^{1-\delta}\) for fixed \(\delta>0\) and \(R_S=O(n/L^{3/2})\) the exponent is \(O(n/L)\). Enumerate if \(a_S<\sqrt n\) and use the grid solver otherwise. Sum directly if \(R_S\le n/L^2\), and otherwise \(\log(2+R_S/d_S)=\Omega(L)\).

For large \(n\) take \(g=\lfloor n^{1/4}\rfloor\) sets, each pair sharing a separate block of \(w=\lfloor\sqrt n/L^{3/2}\rfloor\) tasks. Allocate the remaining tasks to private components of the required size, allowing comparisons within each component and to the shared tasks in its set. Even one set may have linear size. With \(S=\varnothing\), \(R_S=\binom g2w=\Theta(n/L^{3/2})\) and \(d_S=(g-1)w=O(n^{3/4})\). Directly enumerating all shared labels at \(q=n\) costs \(2^{\Theta(n/\sqrt L)}\), while the cover bound takes \(2^{O(n/L)}\operatorname{poly}(n)\).

\section{Proof of the network lemma}\label{proof-of-the-network-lemma}

\subsection{Balance the wires}\label{balance-the-wires}

Let \(k\) be the largest power of two at most \(\min(\tfrac14\log s,\log(s/d))\). If none exists, summing directly in time \(2^{O(s+\theta)}\operatorname{poly}(p)\) fits (2). Otherwise put \(V_0=2^k\). Assign groups greedily to the currently lightest of \(V_0\) nodes by degree. Each load is \(O(s/V_0)\) since \(d\le s/V_0\). Keep internal wires local. Greedily edge-color the remaining multigraph, using at most twice its maximum degree: fewer than that many colors are forbidden at the endpoints of any edge. Route every wire of a color through one common relay, cycling the relays over successive colors. Each color is a matching, so a pair of nodes carries at most one bit for each color assigned to either endpoint as relay. There are \(O(s/V_0)\) colors and \(V_0^2\le s\), giving \(O(s/V_0^2)\) bits per pair. Omit hops of length zero and equate copies at relays, giving a unique extension of each original setting.

\subsection{Labels}\label{labels}

Give a type \(i\ge0\) weight \(i+1\). A label of budget \(a\) consists of two multisets of types of combined weight exactly \(a\). Encode \(j\) bits using weight \(j(j+1)/2\) by putting one occurrence of type \(i\) in the multiset dictated by bit \(i\), starting at zero. Reject other labels locally. Associate one shared label to each pair of nodes. A node table reads all its labels and sums over its internal wires. It costs \(2^{O(s/V_0+\theta)}\operatorname{poly}(p)\) per entry.

Multisets of weight through \(a\) have \(2^{O(\sqrt a)}\) possibilities for \(a\ge1\). Indeed, for \(u=1/\sqrt a\), the natural log of \(\prod_{j\ge1}(1-e^{-uj})^{-1}\) is \(\sum_{m\ge1}1/(m(e^{um}-1))=O(1/u)\), and each multiset contributes at least \(e^{-ua}\). This also bounds a constant number of multisets. Extend sorted prefixes within budget with polynomial overhead per prefix. Zero budgets need no choices.

\subsection{Two ways to separate four corners}\label{two-ways-to-separate-four-corners}

Split the two ends of each shared label, inserting an equality test. In a rectangle write its corners as \(x,y\) above \(u,v\). Here each corner denotes the copy of its diagonal label. Let their budgets be \(a_1\) on \(x,v\) and \(a_2\) on \(y,u\), with \(C=a_1+a_2\). At opposite ends of a diagonal view the two multisets in opposite order. The first gives numbered sources and the second gives targets specified by multiplicity. Thus agreement pairs sources with targets of the same type at the opposite corner in both directions.

Allow each source to choose a target type and a different corner, respecting all target counts. A diagonal transfer requires equal types and has sign one and length zero. A side transfer from \(i\) to \(j\) has length \(i\mathbin{\oplus}j\) (bitwise XOR) and sign \((-1)^{\langle i,j\rangle}\) (binary dot product). On sides touching \(x\) also allow a detour, adding two to the length and reversing the sign. Group the products of signs by grade \(\rho\), the vertical length minus the horizontal length. Grades are even and \(|\rho|\le 2C\), by parity and the sum of endpoint weights.

Summing all grades gives exactly the two diagonal tests. Toggle the detour on the first side transfer touching \(x\), if present. The remaining assignments match all occurrences at \(x\) to \(v\). Equal weight exhausts \(v\), forcing the other diagonal as well. Equal targets are interchangeable, so the surviving assignment has multiplicity one.

For the row separation, split transfers between rows at an intermediate type. At \(y,u\) copy the type. At \(x,v\) use the signed step, with a detour only at \(x\). The resulting walk \(i,\tau,j\) enforces equality along \(xv\) coefficient by coefficient in its length. For \(i\ne j\), flipping a differing bit in \(\tau\) preserves length and reverses sign. For \(i=j\), exactly one positive walk has each nonnegative even length \(2(i\mathbin{\oplus}\tau)\), and the detour cancels every positive length. The side rules and diagonal \(yu\) are unchanged.

The shared message is just two multisets of intermediate types, one per direction. Each half treats outgoing intermediate types as targets and incoming types as numbered sources. Within a half permit only transfers between its two corners or between a corner and the message, using the specified rules. Match arrivals of each type in source order to the corresponding numbered departures in the other half. Cutting in that same order inverts this operation, so no factorial is missing. Grades add, with steps to the message positive and within-row steps negative. For message weight \(w\) each half has grade at least \(w-C\), since \(i\mathbin{\oplus}j\ge j-i\) and a horizontal step costs at most the sum of its endpoint weights. Thus at grade \(\rho\) the shared weight is at most \(C+\rho/2\). This also ensures finiteness before cancellation.

Fix a split of the grade between the two halves, each in \([-C,3C]\). The factor is now a product of local signed counts summed over messages. Transposition gives the column construction with bound \(C-\rho/2\).

Group targets by corner and type with multiplicities \(\mu_j\). Return zero unless their sum equals the source count \(M_s\). For each source \(\sigma\) let \(L_\sigma(X,z)\) sum the signed terms \(X_j z^{\text{grade}}\) of all permitted transfers to class \(j\), including detours. The local count is \([z^\rho X^\mu]\prod_\sigma L_\sigma\), or by repeated-column Ryser, \([z^\rho]\) of

\[ \frac{1}{\prod_j \mu_j!}\sum_{0\le a_j\le \mu_j}(-1)^{M_s-\sum_j a_j}
 \prod_j\binom{\mu_j}{a_j}\prod_\sigma L_\sigma(a,z).\]

The finite differences annihilate monomials with any exponent below \(\mu_j\). Homogeneity leaves only \(X^\mu\), multiplied by \(\prod_j \mu_j!\). Each evaluation uses Laurent polynomials of degree range \(O(C^2)\) and polynomial bit length. Divide exactly over the integers. The tuples are submultisets of weighted targets of total weight \(O(C)\), so time is \(2^{O(\sqrt C)}\operatorname{poly}(p)\) and space is polynomial.

\subsection{Halving the cost}\label{halving-the-cost}

With \(V=2^h\) nodes, \(h>1\) a power of two, form a \(g\) by \(g\) square, \(g=2^{h/2}\). Every pair outside a common row or column is a diagonal of exactly one rectangle. Choose a grade per rectangle. Merge either all rows or all columns, deciding which before choosing the grade splits. Within a merged node sum over its old label copies, testing internal pairs and multiplying old tables and local signed counts. For a row merge each pair of rows shares \(g\) vertical labels and \(\binom g2\) messages. Columns are symmetric.

Pack these entries into one label. Put \(D=1+g+\binom g2\) and in entry \(j=1,\ldots,D-1\) change type \(i\) to \(Di+j\), retaining the direction relative to a fixed order of the merged pair. Since \(Di+j+1\le D(i+1)\), the shifted total weight is at most \(D\) times the sum of the entry bounds. Pad with type zero in the first multiset in that order to reach the exact weight. At either end, restore the fixed orientation before unpacking by residues modulo \(D\). Check exact budgets on carried labels, upper bounds on messages, and that residue zero consists solely of type zero in the first multiset. The required total budget fixes the padding multiplicity. Thus each bundle has exactly one valid code.

For total pair budget \(A\) put \(\Phi=(V-1)^2 A\). Initially \(\Phi=O(s^2)\). Each old pair contributes at most twice its weight to the sum of both new budget totals before packing. Thus

\[ \Phi_{\mathrm{row}}+\Phi_{\mathrm{col}}
 \le 2D(g-1)^2 A\le (g^2-1)^2 A=\Phi.\]

Choose the smaller potential, breaking ties by rows. At name length \(h\) we therefore have \(\Phi=O(s^2h/k)\). At \(h=1\) enumerate the last label.

Put \(T_0=s/\sqrt k\). Along a formula path the grades and splits cost \(O(V_0^2\log s\log(2k))=o(T_0)\) bits. One merged entry sums over \(O(V^{3/2})\) copies of total budget at most \(2A\). The multiset bound and Cauchy-Schwarz give log cost \(O(V^{3/4}\sqrt A)=O(T_0\sqrt h\,2^{-h/4})\), summing to \(O(T_0)\) over name lengths. Product-child indices cost \(O(\log s)\) per level outside the initial polynomially many local factors. Signed-count leaves and the final label add \(O(T_0)\) to log cost. Initial entries cost \(2^{O(T_0+\theta)}\operatorname{poly}(p)\) since \(s/V_0=O(T_0)\). Expand without caching to obtain (2) using \(k=\Theta(\log(2+s/d))\). Store one path of indices, multisets and modular partial sums in polynomial space. After evaluating integer signed counts, the contractions use ring addition and multiplication. All loops and predicates here and in Sections 2-\/-4 operate on polynomially many stored bits. A uniform multitape Turing machine can scan its work tapes for indexed access with polynomial overhead per operation. This proves the network lemma.

\section*{AI methodology}
The author selected the problem and guided the research. AI systems,
including OpenAI Codex, developed the arguments, wrote the manuscript and
code, and formalized components of earlier proof versions in Lean.
Independent AI readers reconstructed the proof. Full Lean formalization
of the current theorem and independent human review remain pending.

\bibliographystyle{alphaurl}
\bibliography{references}
\end{document}